\documentclass[11pt]{amsart}

\usepackage[T1]{fontenc}
\usepackage{lmodern}
\usepackage{amsmath,amssymb,amsthm,mathtools}
\usepackage{booktabs}
\usepackage[hidelinks]{hyperref}
\hypersetup{
  pdftitle={The Stearns-Hunt Barrier for the Exact Time-Optimal k-Server Problem on Weighted Stars},
  pdfauthor={Roman Feldman},
  pdfkeywords={k-server problem, weighted star metrics, offline optimization, Stearns-Hunt hypothesis}
}

\newtheorem{theorem}{Theorem}[section]
\newtheorem{lemma}[theorem]{Lemma}
\newtheorem{proposition}[theorem]{Proposition}
\theoremstyle{definition}
\newtheorem{definition}[theorem]{Definition}
\theoremstyle{remark}

\title[The Stearns--Hunt Barrier for Weighted Stars]{The Stearns--Hunt Barrier for the Exact Time-Optimal $k$-Server Problem on Weighted Stars}
\author{Roman Feldman}
\address{Phystech School of Applied Mathematics and Computer Science,
Moscow Institute of Physics and Technology,
9 Institutskiy per., Dolgoprudny, Moscow Region, 141700, Russian Federation}
\email{feldman.rg@phystech.edu}
\date{}


\begin{document}
\setlength{\emergencystretch}{3em}
\begin{abstract}
The time-optimal $k$-server problem is a variation of the classical $k$-server problem in which the cost of a step is the maximum distance moved by a single server and the total cost is the sum of the step costs. In the classical formulation, each step costs the sum of the distances moved by all servers. The offline version of the problem is NP-hard in general. Whether special cases of practical interest can be solved efficiently remains an important question. Arguably the most interesting case in practice is the metric space defined by a weighted star graph. We prove that an exact polynomial-time algorithm for this case is possible only if the Stearns--Hunt hypothesis on the complexity of SAT is false.
\end{abstract}

\maketitle

\section{Introduction}

The time-optimal $k$-server problem is a variation of the classical $k$-server problem, in which servers process a predefined sequence of requests in a metric space, and the cost per step is equal to the maximum displacement of a single server. This paper considers the offline version, i.e., the sequence of requests is known in advance. Unlike the classical problem, where the displacements of all servers are summed per step, here the cost of the schedule is equal to the sum of the step costs. This time-optimal formulation was studied, in particular, in the paper by Frei et al. \cite{FreiEtAl}.

The offline problem is strongly NP-complete on weighted trees of height at most three and on vertex metrics of unweighted paths \cite{Lomachenko2027}. These results alone do not resolve the issue for star graphs: the complexity on a broader class is not necessarily preserved on its subclass.

Models based on a weighted star graph are used in the analysis of airline networks and the design of transportation and telecommunications networks \cite{BryanOKelly,CarlssonJia,KurokiMatsui}. A connection to such models also arises in the tool replacement problem. The paper by Cherniavskii et al. considers a related problem in which the transition matrix between tools is defined by a weighted star graph \cite{CherniavskiiEtAl}. If exactly one tool is required for each task, the corresponding sequence of requests defines the standard $k$-server problem on this star metric.

Thus, the weighted star is an important class of graphs for practical study both in the time-optimal offline $k$-server problem and in closely related problems. In this paper, we establish a conditional barrier for an exact polynomial-time algorithm on weighted stars. Detailed formulations of the model and the Stearns--Hunt hypothesis are given in the corresponding section.

\section{Model and Hypothesis}

\subsection{Problem Model}

Let $X$ be a finite set of points with a weighted star metric. Each leaf $x$ has positive rational radius $w_x$, with
\[
 d(x,y)=w_x+w_y \quad (x\ne y), \qquad d(x,x)=0.
\]
The optional center is a single point of radius zero. Distinct servers may occupy the same point. The instance contains the explicitly specified initial positions of $k$ labeled servers and a sequence $\sigma=(r_1,\ldots,r_N)$ of requests to individual points. The labels make the servers distinguishable and number them $1,\ldots,k$. A configuration $C_t$ maps the $k$ server labels to points of $X$. A schedule is a sequence $C_0,\ldots,C_N$ starting at the given configuration $C_0$, with $r_t$ occupied in $C_t$ for each $t=1,\ldots,N$. The cost of the schedule is
\[
 \sum_{t=1}^{N}\max_{i\in[k]}d(C_{t-1}(i),C_t(i)).
\]
Let $\operatorname{OPT}$ denote the minimum schedule cost for this instance. The decision problem asks whether there exists a schedule with a cost no greater than the given threshold $U$. The runtime is measured relative to the total length of the input in bits $P$. The initial positions of the servers and the sequence of requests are specified explicitly. The number of servers is part of the input. Weights and the decision threshold are encoded as binary rational numbers.

For brevity, we will henceforth refer to a point other than the center as a leaf, and an edge from the center to a leaf as a spoke. The weight of a leaf $w_x$ is equal to the length of the corresponding spoke. We will refer to this same quantity as the radius of the leaf. These are conventional geometric names for points and distances in the star metric. When the center is not included in the set of points, it remains an auxiliary point that defines these distances.

\subsection{The Stearns--Hunt Hypothesis}

The 3-SAT problem asks whether it is possible to make a formula true that is a conjunction of clauses, each of which contains no more than three literals. A literal is a variable or its negation. We use the variable-count formulation of the Stearns--Hunt hypothesis (SH), equivalent to the original hypothesis by \cite[Theorem~2.4]{BrunnerEtAl}. The original hypothesis is due to Stearns and Hunt \cite{StearnsHunt}. It asserts that for any fixed $\eta\in(0,1)$ there is no deterministic algorithm that solves 3-SAT over $n$ variables in time
\[
 2^{O(n^{1-\eta})}L^{O(1)},
\]
where $L$ is the length of the input formula. The parameter $\eta$ is fixed and does not depend on $n$. For example, for $\eta=1/2$, the hypothesis prohibits algorithms with runtime $2^{O(\sqrt n)}L^{O(1)}$. The polynomial factor in $L$ accounts for the costs of reading and processing the input.

The hypothesis remains unproven, and it is unknown whether it follows from the inequality $\mathrm{P}\ne\mathrm{NP}$.

\section{Main Result}

\begin{theorem}\label{thm:sh}
Suppose SH holds. For any fixed $\varepsilon>0$, there is no deterministic algorithm for the exact decision problem on weighted star metrics with runtime
\[
 2^{O((\log P)^{2-\varepsilon})}.
\]
In particular, SH rules out deterministic exact polynomial time. The same conclusion applies to the computation of the exact optimum.
\end{theorem}

\section{Proof of the main result}

\noindent\textbf{Proof idea.} We decompose the variables of a 3-SAT formula into $h$ disjoint sets. Each possible Boolean assignment of the variables in a set is encoded by a letter of the alphabet. Selecting one letter for each set determines the assignment of all variables. We forbid the tuples of letters that falsify a clause.

\subsection{Reducing a system of constraints to a star problem}\label{subsec:encoding-proof}

Consider $h\ge1$ coordinates with alphabet $\{0,\ldots,q\}$, where $q\ge1$. A forbidden tuple specifies a symbol for each coordinate in a nonempty set of at most three distinct coordinates. A vector violates a prohibition if it has all the specified symbols. A vector is feasible if it violates none of the prohibitions. Given $T$ forbidden tuples, use $S=T+1$ blocks of requests and one test between each pair of successive blocks. The first and last logical phases of a block are its two faces. A \emph{seam} is the test and its two reset phases. We will associate a vector with each block and show that a seam preserves that vector while testing its designated prohibition.

\subsubsection{Construction of the reduction}

A data group consists of $M$ distinct leaves of the same radius. Each logical phase requests data leaves, all $Q$ parking sites, and a fresh group of $G$ control leaves. The parking group consists of $Q$ distinct sites. A snapshot is a configuration that occupies all sites requested in a phase. A gate is the transition between consecutive snapshots. Its effective duration is the sum of step costs between them. The labeled endpoint matching of any schedule fits that duration by the triangle inequality. To construct a schedule, a matching of endpoints can be executed in one step at the first request of the arriving phase.

Use the parameters
\[
\begin{gathered}
 M=4,\qquad W=100(h+1),\qquad g=W/2,\qquad J=3W/4,\qquad \lambda=1/64,\\
 U_i=W+4(h-i)+1,\qquad V_i=U_i+1,\qquad D=V_1+1,\\
 \delta_i=\frac{4^{h-i}}{128qhS4^{h-1}},\qquad Q=3Mq,\\
 G=Q+3Mqh+6Mq+1,\qquad k=G+Q+3Mqh.
\end{gathered}
\]
In particular, $2(G-Q)=k+1$. The parking leaves have radius $m_0=1$ in the leaf-only construction. In the variant that includes the center, one parking site is the center and the other $Q-1$ have radius $m_0=\eta$, where
\[
 \eta=\frac{\delta_h}{4S4^h}.
\]
Set $\nu=0$ in the leaf-only variant and $\nu=\eta$ in the other variant.

At level $i\in[h]$, each family $X\in\{L,E,F,R,A,B\}$ consists of $q$ data groups $X_{i,j}$ indexed by $j\in[q]$. Write $X_i=\bigcup_{j=1}^qX_{i,j}$ and $X_{i,>r}=\bigcup_{j=r+1}^qX_{i,j}$. A group with threshold $\alpha$ has radius $\alpha-m_0$, where
\[
 \alpha=
 \begin{cases}
 U_i+j\delta_i,&X\in\{L,E,F,R\},\\
 V_i+2j\delta_i,&X\in\{A,B\}.
 \end{cases}
\]
The distance from a data leaf to any noncentral parking site is $\alpha$. The minimum distance to a parking site is $\alpha-\nu$. The groups have disjoint names. For each data group we provide one alternate name, at the same radius, for one of its $M$ leaves. A block uses the same version of that name at every occurrence of the group.

A block has the $4^h$ logical phases at the leaves of an ordered four-ary tree of height $h$. In its forward orientation a node at level $i$ reads children $0,1,2,3$ in their local forward, reverse, forward and reverse order, respectively. A reverse orientation reverses the logical sequence and its intervening gate types. Each phase inherits the data requests of its ancestors. At level $i$ the inherited requests in children $0,1,2,3$ are, respectively,
\[
 L_i,\qquad A_i\cup E_i,\qquad B_i\cup F_i,\qquad R_i.
\]
The two outer gates of that node are local gates with base duration $U_i$. The central gate has base duration $V_i$. Consecutive blocks have opposite orientations, so a seam connects two copies of the same logical face of a forward block. Its test gate has base duration $D$.

The first phase has a uniform control group of radius $g$. In physical chronological order, each main gate, including each test gate, leaves a uniform control group and arrives at a fresh control group with radii $\theta-g+s$, where $\theta$ is its base duration. A local gate has $M$ targets of offset $s=j\delta_i$ for each $j\in[q]$ and $2Mq$ targets of offset $s=1/2$. A central gate has $2M$ targets of offset $s=2j\delta_i$ for each $j\in[q]$. A test gate has the offsets specified below. All other targets have offset zero. A raised target is called a guard. Every main gate is followed by two reset phases. Their new control radii are $J-(\theta-g+s)$ and then $g$, with base durations $J$ and $J-\theta+2g$. The three arriving phases request the same data and parking sites. The final uniform phase is the arriving logical phase. The reset phases are inserted after the logical order has been chosen, including when a block is reversed.

At a type-0 face at level $i$, use the groups $B_{i,v_i+1}$ and $E_{i,q-v_i+1}$ to test $c_i\le v_i$ and $c_i\ge v_i$, respectively. At a type-3 face use $A_{i,v_i+1}$ and $F_{i,q-v_i+1}$. These are the groups in the corresponding suffixes when the predicates are true, as proved below. Omit a comparison that holds on the entire alphabet, so no index exceeds $q$. On the first face of a forward block all levels are type 0. On its last face the first level is type 3 and the deeper levels are type 0, since its last child is reversed. For the $a$ nonvacuous comparisons of one test, set $p=a-1$. There are $1\le a\le6$ comparisons. The arriving block switches the designated leaf in each selected group from its current name to the alternate name. All other names are inherited from the preceding block. Give $Q-p$ test targets offset $1/2$.

Place all servers at an extra leaf of radius $4W$. Add a leaf from $A_{1,q}$ to the first phase's demands and write $w_*$ for its radius in the chosen metric. This radius is maximal among the phase sites. Put
\[
 U=4W+w_*+\sum_e\theta_e+\lambda,
\]
where the sum uses the base duration of every main gate and reset gate, including those in seams. For the leaf-only variant put $\mu=2$, and for the variant with the center put $\mu=\eta$. In each phase list the requested sites in a fixed order and repeat the list $1+\lfloor U/\mu\rfloor$ times. The request sequence consists of the individual requests in these lists.

\begin{lemma}[Forcing snapshots and base durations]\label{lem:snapshots}
A schedule of cost at most $U$ supplies a stationary snapshot in every phase. With one such snapshot chosen per phase, each effective gate duration $\tau_e$ satisfies $\theta_e\le\tau_e\le\theta_e+\lambda$. Moreover,
\[
 \sum_e(\tau_e-\theta_e)\le\lambda.
\]
\end{lemma}
\begin{proof}
Every positive step costs at least $\mu$. All nonparking radii exceed one. For the reflected control radii this follows from $J-(\theta-g+s)\ge W/4-4(h-1)-7/2>1$. Thus distinct points are at distance at least two in the leaf-only case and at least $\eta$ with the center. Thus some complete repetition in each phase has zero movement, including the step serving its first request. Its stationary configuration occupies every requested site. The initial interval costs at least $4W+w_*$ because it reaches the required leaf from the common start.

Each of the control groups at the endpoints of a gate has at least $G-Q$ sites with the baseline radius, obtained by using offset zero in that phase. Since $2(G-Q)>k$, some label occupies a baseline site on both sides. The sites are distinct and their radii sum to $\theta_e$. The triangle inequality gives $\tau_e\ge\theta_e$ on each interval, even if a server visits other sites between the snapshots. The initial interval and the intervals between snapshots are disjoint, so the definition of $U$ bounds the sum of all nonnegative excesses by $\lambda$.
\end{proof}

We use three consequences of these duration bounds. All reset bounds are below the smallest activation threshold $\alpha-\nu$ of a data group. At a reset the largest possible bound is $J+\lambda$, below every data radius. Thus data sites keep their occupants at resets. At a main gate, a move involving a data site can only stay at its site or connect data and parking. Indeed the data radii are at least $W$, both main-gate control groups have radii at least $g$, and $D+\lambda<\min(2W,W+g)$. The extra initial leaf of radius $4W$ is also out of reach. Finally, the four-unit separation of levels keeps level-$i$ data fixed at the main gates of deeper nodes. The unit separation of $U_i$ and $V_i$ keeps the families $A_i,B_i$ fixed at both local gates of level $i$. These comparisons use $2q\delta_i\le\lambda$ and $0\le\nu<\delta_h\le\delta_i$.

\begin{lemma}[A capacity bound for a recursive block]\label{lem:block-capacity}
For a node $v$ at level $i=i(v)$, let $b_L(v),b_R(v)$ count the thresholds $U_i+j\delta_i-\nu$ reached at its local gates, and let $c(v)$ count the thresholds $V_i+2j\delta_i-\nu$ reached at its central gate. Put
\[
 Z=\sum_v\delta_{i(v)}\bigl(b_L(v)+2c(v)+b_R(v)\bigr)
\]
for one block, summing over its internal nodes. Then $Z\ge\lambda/S$. Equality holds only if every path from the root to a logical phase uses the full data capacity.
\end{lemma}
\begin{proof}
At level $i$, the direct requests and the data that must remain through gates give the following required groups throughout each child. We suppress the argument $v$.
\[
\begin{array}{clc}
\toprule
\text{child}&\text{required groups}&\text{number}\\
\midrule
0&L_i,A_i,B_{i,>c},E_{i,>b_L}&4q-b_L-c\\
1&L_{i,>b_L},A_i,B_{i,>c},E_i&4q-b_L-c\\
2&R_{i,>b_R},B_i,A_{i,>c},F_i&4q-b_R-c\\
3&R_i,B_i,A_{i,>c},F_{i,>b_R}&4q-b_R-c\\
\bottomrule
\end{array}
\]
For children 0 and 1, all $A_i$ are demanded in child 1 and fixed across the left local gate. The $B_i$ demanded in child 2 have their suffix above $c$ fixed across the central gate. This suffix also stays across the left local gate. Across that local gate the $E_i$ groups above $b_L$ must already be present in child 0 and the $L_i$ groups above $b_L$ must remain in child 1. For children 2 and 3, the same reachability argument carries all $B_i$ from child 2 to child 3 and the suffix $A_{i,>c}$ from child 1 through children 2 and 3. It carries $R_{i,>b_R}$ from child 3 to child 2 and $F_{i,>b_R}$ from child 2 to child 3. The indicated level-$i$ groups stay through every deeper and reset gate within each child, since the bounds are below their activation thresholds. The reachability argument works in either chronological order because the distances are symmetric.

After reserving $G+Q$ sites at a logical phase, there are at most $3Mqh$ servers for the required data. Divide by $M$ and subtract the required group count along a root-to-phase path. Its residual capacity is the sum of $b_L+c-q$ on its left branches and $b_R+c-q$ on its right branches. It is nonnegative for each path. A level-$i$ node has $2\cdot4^{h-i}$ logical phases on each side. Sum the nonnegative residual capacities and multiply by $1/(256qhS4^{h-1})$. This gives
\[
 Z\ge \sum_{i=1}^{h}4^{i-1}2q\delta_i=\frac{1}{64S}=\lambda/S.
\]
At equality each residual capacity is zero. The required data sites, control leaves and parking sites then occupy all $k$ distinct positions, with exactly one server at each. A phase inserted before an arriving logical phase has the same required data, since the intervening reset gates keep data fixed. The same count saturates these snapshots as well.
\end{proof}

\begin{definition}[Saturated block]\label{def:saturated}
A block is saturated if $Z=\lambda/S$.
\end{definition}

\begin{lemma}[Fixing thresholds and decoding coordinates]\label{lem:decode}
In every schedule of cost at most $U$, every block is saturated and $b_L=b_R=q-c$ at each node. A single vector in $\{0,\ldots,q\}^h$ is readable on either face of each block. Each internal main gate pays its base duration plus the corresponding threshold increment. Tests and resets pay their base durations.
\end{lemma}
\begin{proof}
Let $Z_{\rm all}$ be the sum of $Z$ over the $S$ blocks. Each of the $S(4^h-1)$ internal main gates pays its contribution to $Z_{\rm all}$ above its base, up to a possible early gain of $\nu$. By Lemmas~\ref{lem:snapshots} and~\ref{lem:block-capacity},
\[
 \lambda\le Z_{\rm all}\le\lambda+S(4^h-1)\nu.
\]
The right excess is less than $\delta_h$. Both $Z_{\rm all}$ and $\lambda$ are integer multiples of $\delta_h$. Hence $Z_{\rm all}=\lambda$, and every block is saturated.

Write $\widehat b_L,\widehat b_R,\widehat c$ for counts at the unshifted thresholds $U_i+j\delta_i$ and $V_i+2j\delta_i$. They are at most the corresponding early counts. For a local gate, $M(3q-\widehat b)$ guard targets are unreachable from the old uniform controls. All offsets $1/2$ exceed the allowed excess $\lambda$. These targets require parking sources. At least the same number of old controls must use parking targets, since there are $G$ controls in each snapshot and no data-control moves fit. The remaining parking capacity is at most $M\widehat b$ data changes in each direction. At the central gate the analogous count is $2M(q-\widehat c)$ unreachable targets and at most $M(q+2\widehat c)$ data changes in either direction. This reasoning uses the $Q$ occupied parking sites on both sides and applies to reversed logical orders since the physical gate still leaves a uniform bank.

The two central rows of the table require $M(2q+c-b_L)$ data departures and $M(2q+c-b_R)$ arrivals in forward order. The counts switch sides in reverse order. Comparison with $M(q+2\widehat c)$ and $\widehat c\le c$ gives $b_L+c\ge q$ and $b_R+c\ge q$. At equality in the weighted sum from Lemma~\ref{lem:block-capacity}, every one of these nonnegative differences must vanish. Thus $b_L=b_R=q-c$. The central gate now requires $M(q+2c)$ changes, so $\widehat c=c$. Each local gate needs $Mb$ changes and hence $\widehat b=b$. Therefore the internal main gates pay their full unshifted increments, which sum to $\lambda$. The global budget leaves exactly the base durations for the resets and test gates. All available data changes at an internal main gate are used by its own level, so no other level changes its occupied sites there.

In a bottom-level node the suffix groups on either face determine $c_h$. Inductively, adjacent children of a higher node expose the same type of face because their orientations alternate. Data at the deeper levels stay across their joining gate, so the vectors of those children coincide. The node appends its own value $c_i$ to this common deeper vector. On a type-0 face, the two suffixes are $B_{i,>c_i}$ and $E_{i,>q-c_i}$. On a type-3 face they are $A_{i,>c_i}$ and $F_{i,>q-c_i}$. Thus the specified test groups are occupied exactly when their comparisons hold. The face types for the whole block are the ones specified in the construction.
\end{proof}

\begin{lemma}[Correctness of the forbidden-tuple test at a seam]\label{lem:seam}
Let two saturated block faces meet at a seam. At its base duration $D$, the test gate admits a matching from the departing face to the arriving guard phase if and only if their vectors coincide and the common vector avoids the corresponding forbidden tuple. The arriving data are those of the next block face, since both intervening resets keep data fixed.
\end{lemma}
\begin{proof}
The $Q-p$ raised targets need parking sources, leaving at most $p$ parking slots in each direction for data changes. Let $c$ and $c'$ be the two vectors. A change of $|c_i-c_i'|$ at coordinate $i$ removes that many full groups from one suffix and inserts the same number in the complementary suffix. These changes alone need at least $M\sum_i|c_i-c_i'|$ slots in each direction. A name switch in a group occupied on both sides adds one more slot in each direction.

If the sum of coordinate differences is at least two, the group changes require at least eight slots and $p\le5$. If the sum is one and $a\le4$, four slots already exceed $p$. For $a=5$ or $a=6$, the test includes at least two or three interior forbidden values, respectively, since each tested coordinate gives at most two nonvacuous comparisons. At least one or two of these interior coordinates agree across the seam, respectively. At each agreeing interior coordinate at least one of the two comparison groups is occupied on both sides. The corresponding switches add one or two slots to the four group changes, exceeding $p=4$ or $p=5$. Therefore a feasible seam has $c=c'$.

For equal vectors, the necessary data changes are exactly the name switches in groups whose comparison is true. In that case the tuple is realized precisely when all $a$ comparisons hold, requiring more than $p=a-1$ slots. If at most $p$ hold, keep common data fixed and route the switched sites through parking. All data-to-parking distances are at most $V_1+2q\delta_1<D$. Match baseline controls directly and use parking for the raised control targets and the corresponding departing controls. Every needed control-parking distance is at most $D$, and remaining parking sources and targets can be matched to each other. The reset phases keep the arriving data and parking sites fixed. This gives a feasible seam when the tuple is avoided.
\end{proof}

\begin{proposition}[Correctness of the reduction]\label{prop:encoding}
The construction produces an instance with $\operatorname{OPT}\le U$ if and only if the given forbidden tuples admit a feasible vector. All servers start at a single point and each request specifies a single point. The center may be included or excluded. A common scaling gives positive integer spoke lengths and an integer threshold. The instance can be written in $\operatorname{poly}(S,q,h,4^h)$ bit time.
\end{proposition}
\begin{proof}
Lemmas~\ref{lem:snapshots} and~\ref{lem:decode} give the saturated configurations and their vectors for any schedule within the budget. Lemma~\ref{lem:seam} forces a common vector across all $S$ blocks and shows that it avoids every forbidden tuple.

Conversely, fix a feasible vector. At each node of level $i$, choose $c=c_i$ and $b_L=b_R=q-c_i$. Occupy exactly the table's groups at all levels together with the control and parking demands. These are $k$ distinct sites per snapshot. The first stock contains $A_{1,q}$ and is reachable in one step for $4W+w_*$. At an internal local gate, the changed data groups have indices at most $b$ in the $U_i$ families. Their leaves can move to or from any parking site at $U_i+b\delta_i$. There are $Mb$ data changes in each direction. At the central gate, the changed $A_i$ and $B_i$ groups have indices at most $c$, and the changed $U_i$ families have smaller thresholds than $V_i$. Thus the $M(q+2c)$ changes in each direction fit at $V_i+2c\delta_i$. These counts equal the available parking capacities after allowing for the guards. Match reachable controls directly. Send one departing control per unreachable target to parking, and reach all such targets from parking. The corresponding control-parking distances fit because the parking radii are at most one, the guard offsets at most $1/2$ and $g\ge100$. Match the remaining parking sources and targets between themselves. The first reset matches each control to its reflected radius at cost $J$. The second matches to the uniform group at cost at most $J-\theta+2g$, and both keep the data and parking sites fixed. The seams are feasible by Lemma~\ref{lem:seam}. Execute each matching at the first request of its arriving phase, and serve the remaining requests stationary. Each block pays $\lambda/S$ above its internal base durations, so the schedule costs at most $U$.

There are $O(S4^h)$ phases, each listing $O(qh)$ names before repetition. The base durations and $U$ are polynomial in $S,q,h,4^h$, as is $1/\eta$. All radii and $U$ have a common denominator of bit length $O(h+\log(q+1)+\log(S+1)+\log(h+1))$. All radii other than the optional center are positive. Repetition and common scaling therefore allow explicit construction within the stated bound, including if the entire distance matrix is written.
\end{proof}

\subsection{Reduction from 3-SAT}\label{subsec:sat-reduction}

\begin{proof}[Proof of Theorem~\ref{thm:sh}]
Let $\varphi$ be a 3-CNF formula on $n\ge1$ variables with duplicate clauses removed. Constant formulas and formulas with an empty clause can be decided directly. Partition the variables into $h=\lceil\sqrt n\rceil$ groups of size at most $b=\lceil n/h\rceil$. Coordinate $i$ represents the assignment to group $i$ by a string of $b$ bits, with unused bits ignored. The alphabet has size $2^b$, so $q=2^b-1$. A clause involves at most three groups. For each combination of their strings that falsifies the clause, forbid the corresponding tuple of symbols. The resulting constraints admit a feasible vector exactly when $\varphi$ is satisfiable. The number of tests is $T\le |\varphi|2^{3b}$, and the construction takes $S=T+1$ blocks.

There are only polynomially many distinct clauses of width at most three. After polynomial preprocessing in the original formula length $L$, Proposition~\ref{prop:encoding} constructs the star in time $2^{O(\sqrt n)}$ and gives $P\le2^{O(\sqrt n)}$. If the star decision problem had an algorithm running in $2^{O((\log P)^{2-\varepsilon})}$ for a fixed $0<\varepsilon\le1$, we could decide 3-SAT in time
\[
 \bigl(2^{O(\sqrt n)}+2^{O(n^{1-\varepsilon/2})}\bigr)L^{O(1)}
 =2^{O(n^{1-\varepsilon/2})}L^{O(1)}.
\]
This contradicts SH. For $\varepsilon>1$ the hypothesized bound is at most the bound for $\varepsilon=1$, which already excludes polynomial time. An exact optimization algorithm would solve the decision problem by comparing its returned optimum with $U$.
\end{proof}

\section{Discussion}

This result highlights the contrast between the classical offline $k$-server problem and its time-optimal version. In the classical problem the cost is the sum of the distances moved by all servers. For a known request sequence the optimum can be found in polynomial time, for example by a reduction to minimum-cost flow \cite{KoutsoupiasSurvey}. In the time-optimal problem the cost of each step is the maximum distance moved by any one server, which couples the movements of the servers within that step through a common time cost. Strong NP-completeness of the decision problem was previously proved on shallow weighted trees and on paths \cite{Lomachenko2027}. Under SH, our result rules out a deterministic exact polynomial-time algorithm even for a weighted star.

A star has a simple structure and is an important special case. The conditional barrier to exact optimization suggests studying approximation algorithms, their accuracy guarantees, and trade-offs between solution quality and running time.

\end{document}